\documentclass[a4paper,fleqn]{cas-sc}

\usepackage[numbers]{natbib}
\usepackage{lineno}
\usepackage{xcolor}
\usepackage{footnote}
\makesavenoteenv{tabular}
\makesavenoteenv{table}
\definecolor{lightblue}{HTML}{25BDFF}
\def\tsc#1{\csdef{#1}{\textsc{\lowercase{#1}}\xspace}}
\tsc{WGM}
\tsc{QE}

\usepackage{siunitx-v2}
\begin{document}
\let\WriteBookmarks\relax
\def\floatpagepagefraction{1}
\def\textpagefraction{.001}

\shorttitle{}    

\shortauthors{}  

\title [mode = title]{Overhead-free quantity calculus for ODE solvers}

\affiliation[1]{organization={Department of Computer Science, UiT The Arctic University of Norway},
	addressline={Postboks 6050 Langnes}, 
	postcode={9037},
	city={Tromsø},
	country={Norway}
	}
	
\affiliation[2]{organization={Centre for New Antibacterial Strategies, UiT The Arctic University of Norway},
	addressline={Postboks 6050 Langnes}, 
	postcode={9037},
	city={Tromsø},
	country={Norway}
}

\affiliation[3]{organization={Research Software Engineering, UiT The Arctic University of Norway},
	addressline={Postboks 6050 Langnes}, 
	postcode={9037},
	city={Tromsø},
	country={Norway}
}

\affiliation[4]{organization={Helse Nord RHF},
	addressline={Postboks 1445}, 
	postcode={8038},
	city={Bodø},
	country={Norway}
}

\author[1,2]{Jakob Peder Pettersen}[orcid=0000-0002-3485-1634]
\ead{jakob.p.pettersen@uit.no}
\ead[url]{https://en.uit.no/ansatte/person?p_document_id=857639&p_dimension_id=88138}
\credit{Conceived the project, developed the prototype for the software, conducted the benchmark, wrote first draft of the paper}
\cormark[1]
\cortext[1]{Corresponding author}

\author[3]{Gregor Decristoforo}[orcid=0000-0002-7616-0946]
\ead{gregor.decristoforo@uit.no}
\ead[url]{https://en.uit.no/ansatte/person?p_document_id=533168&p_dimension_id=156422}
\credit{Developed the software prototype into a fully featured Julia package}

\author[1,2,4]{Einar Holsbø}[orcid=0000-0002-9728-2088]
\ead{einar.j.holsbo@uit.no}
\ead[url]{https://en.uit.no/ansatte/person?p_document_id=618722&p_dimension_id=88138}
\credit{Supervised the project, provided funding}

\begin{abstract}
Quantity calculus, the handling of units of measure, is essential to all natural sciences. Numerous software systems and packages for handling quantities and units exist to protect against dimensional and conversion errors. These computer implementations usually offer good support for basic operations such as arithmetic, comparisons and conversions. However, for more complex operations including numerical optimization, linear algebra, regression, and differential equations, software support for consistent handling of quantities and units is often lacking. This paper discusses the state of quantity calculus for ODE solvers with an emphasis on the Julia programming language, which enables overhead-free quantity calculus through metaprogramming, just-in-time compilation and multiple dispatch. We introduce a heterogeneous array structure which enables more ODE problems to be solved with unit checking in a performant and user-friendly manner. Our benchmark on a heterogeneous ODE system shows that our structure only incurs a minor performance penalty for raw numbers with no detectable additional overhead for unit checking. Finally, we discuss the remaining challenges of the field  and propose future directions.
\end{abstract}

\begin{highlights}
\item Correct handling of units of measure is important in scientific computing
\item Computer support for quantity calculus rarely extends to differential equation solvers
\item We explain how unit checking in ODE solvers can be achieved without runtime overhead
\item We introduce a data structure that enables solving complex ODE problems with unit checking
\item We propose an approach for enabling unit checking for a wider range of ODE solvers
\end{highlights}


\maketitle

\section{Introduction}

In the real world, the quantities we observe are not just numbers, but also carry a reference that explains what these numbers relate to\cite{Flater2018}. For instance, the loading capacity of an elevator is not given as just ``$800$'' or ``$800$ airplanes'', but with a unit for mass such as ``\SI{800}{\kilogram}''. Getting the units of measure right is therefore a paramount concern in almost all scientific calculations. In natural sciences, it is a common practice that the units follow the numbers when the computations are written out in order to prevent mistakes. Unit errors can for instance be confusing feet with meters or dividing time by distance to calculate speed.

\emph{Quantity calculus} (the mathematical rules to handle units of measure) may be handled intuitively by a human calculating by hand, whereas a computer needs to have these rules explicitly programmed. Some of the core rules are\cite{deBoer1995}:

\begin{itemize}
	\item Two quantities can be added if and only if they represent the same dimension. Hence, a calculation such as $\SI{4}{\meter} + \SI{10}{\meter}$ makes sense as it adds two distances, whereas $\SI{4}{\meter} + \SI{10}{\square\meter}$ is undefined as it attempts to add a distance and an area. A computation adding quantities with two different units for the same dimension such as $\SI{4}{\meter} + \SI{13}{ft}$ is also valid, but more care is needed as the answer is not simply obtained by adding the numeric parts of the quantities together.
	\item Any two quantities can be multiplied. The unit of the product will be the product of the units of the factors. For instance, $\SI{4}{\meter}\cdot \SI{10}{\square\meter}$ is defined and has unit $\si{\meter\cubed}$.
\end{itemize}

To date, multiple software libraries have been constructed for quantity calculus\cite{McKeever2021,Flater2018}, see Table \ref{tab:software_examples} for examples.

Still, in scientific computing, quantity calculus is often handled on an ad hoc basis where the unit of measure is provided as a comment in the code or is assumed from the context\cite{McKeever2021}. When the software itself does not enforce unit consistency, confusions and mistakes can lead to erroneous results. One of the most infamous examples of how such negligence can have catastrophic consequences is the Mars Climate Orbiter accident. The orbiter burned up in Mars' atmosphere in 1999 due to one part of the software system using metric units and the other part using English units\cite{Lloyd1999}.

Why then is not automated unit checking an integral part of all scientific computing? While this may be caused by a variety of factors including lack of awareness or societal factors such as lack of acceptance\cite{McKeever2021}, we will focus on the predominant technical challenges. We will discuss some of the problems and how recent existing work has addressed them:

\begin{itemize}
	\item Quantities with units are different data types than plain numbers and therefore need operator and function overloading to have the same look and feel as pure numeric calculations.
	\item Unit checking incurs computational overhead.
	\item Most scientific computing environments support only a limited number of data types and data structures for complex procedures such as linear algebra, numeric optimization and differential equations. In such an environment, unit checking is often restricted to basic operations.
	\item The default array model in most programming languages is unsuitable for unit checking in complex problems.
\end{itemize}

Although these points extend to many of the applications of quantity calculus, we will focus our discussion on ordinary differential equation solvers.

Next, we will introduce our contribution for resolving these challenges; the array structure \texttt{HeterogeneousVector} from the new Julia package \texttt{HeterogeneousArrays}. We will briefly explain its design choices and how it is implemented to conform to our requirements.

Finally, we discuss remaining limitations in the field and propose further directions.

\begin{table}
	\caption{Examples of quantity calculus software libraries}\label{tab:software_examples}
	\begin{tabular*}{\tblwidth}{@{}LLL@{}}
		\toprule
		Programming language & Library & Method of unit inference  \\
		\midrule
		Java & \texttt{indriya}\cite{Dautelle2023}\footnote{Reference implementation of \texttt{JSR 385 Units of Measurement}} & Runtime with some compile-time checks through generics\\
		Julia & \texttt{Unitful}\cite{Keller2023} & Type-level metadata resolved at compile-time during type inference \\
		Julia & \texttt{FlexUnits}\cite{Ruben2026} & Hybrid between runtime and type-level metadata resolved at compile-time\\
		Julia & \texttt{DynamicQuantities}\cite{Cranmer2026} & Runtime \\
		R & \texttt{units}\cite{Pebesma2016} & Runtime\\
		Python & \texttt{Pint}\cite{Grecco2026} & Runtime \\
		C++ & \texttt{Boost.Units}\cite{Schabel2017} & Type-level metadata resolved at compile-time during type inference\\
		Python with JAX & \texttt{SAIUnit}\cite{Wang2025} & Compile-time metadata through computation graph inference\\
		\bottomrule
	\end{tabular*}
\end{table}

\section{Challenges to automated quantity calculus}

\subsection{Operator and function overloading}

The most straight-forward way to implement a scalar quantity with a unit is to create a wrapper type around the underlying numeric type and let the outer type support unit-aware operations such as addition, multiplication, and division. However, already at this point friction may occur. While it is almost always possible to implement unit-aware methods and functions, it may require writing the operations differently compared to plain numbers. For instance, a simple expression such as \verb|a + b| may not work on unit-aware quantities if there is no way to overload the \verb|+| operator for this type. Instead, the user must resort to a completely different syntax such as writing \verb|UnitAdd(a,b)|. Not only may this look unfamiliar and verbose for an operation which is logically equivalent to adding two plain numbers, it also prevents code reuse as it makes it harder to convert code which uses plain numbers to become unit-aware. The same problem may occur for functions as well\footnote{Although we view operators as being functions which are invoked by special syntax, many programming languages still treat them as separate entities}. Let us consider a programming language that has a square root function as a part of its standard library, invoked by \verb|Math.sqrt(x)|. In many cases it is not possible to create an overload of \verb|Math.sqrt()| that works for quantities with units, so the code for calling the function must be written differently such as \verb|UnitLib.sqrt(x)|.

For the reasons mentioned, languages that do not support function or operator overloading, such as C and Java, are less convenient to use for automated quantity calculus. On the other side of the spectrum, some languages such as C++ and Julia offer full support for overloading functions and operators meaning quantity calculus can in theory be written the same way as calculations with plain numbers. In other cases such as with the Python package \texttt{Pint}, some operations such as addition and absolute value are overloaded for quantities, but standard library functions like \verb|math.sqrt()| cannot, meaning that \texttt{Pint}'s own implementation has to be used in this case.

\subsection{Computational overhead}

In automated quantity calculus, operations will not just involve raw numbers, but also units. Hence, a calculation such as $\SI{5}{\second}\cdot \SI{3}{\meter\per\second}= \SI{15}{\meter}$ actually involves two computations, a numeric one on the numbers ($5\cdot 3=15$) and a symbolic one on the units ($\si{s}\cdot \si{\meter\per\second} = \si{\meter}$).

In a quantity calculus system with runtime unit handling the numeric and symbolic computations are run at the same time. This is the simplest and most flexible approach, but comes with a caveat: The numeric calculation is usually much faster to execute than the symbolic one because a numeric multiplication can take advantage of a highly optimized CPU instruction, whereas a symbolic multiplication of two units requires the CPU to extract and process the representation of the units, which is a multi-step process. Hence, runtime type checking and inference has an intrinsic overhead, making the computations slower than letting the computer process the raw numbers after the humans have handled unit inference.

The overhead can be alleviated by increasing the number of arithmetic operations handled by the same symbolic unit computation by performing array operations with many identical arithmetic operations, but with only one symbolic unit operation. Quantity calculus libraries such as \texttt{Pint} in Python and \texttt{units} in R attach a common unit of measure for all elements of an array. Hence, an element-wise multiplication of two arrays with quantities, each of length $1000$, requires $1000$ numeric multiplications, but only one symbolic multiplication of the units, considerably reducing the relative overhead of quantity calculus.

A more elegant solution to the performance problem involves a two-stage process where quantity calculus with unit checking and conversions is performed before any numeric data is processed by compiling an intermediate version of the program. When the program later processes the numerical data, there is no overhead from quantity calculus as the these checks already have been carried out. This can be an attractive option for large problems because the burden of quantity calculus in this approach is typically only dependent on the algorithm being implemented, but is independent on the input size of the problem. For large enough problems, the overhead of quantity calculus will then be negligible compared to the numeric computations. In an ahead-of-time compiled programming language the compiler will handle the quantity calculus before the program is even run. This is the case with the C++ library \texttt{Boost.Units}\cite{Schabel2017} which provides unit checking at compile-time through the template system of C++. However, requiring that the software is compiled before it is run, can be cumbersome for exploratory and interactive use as the compilation process is an additional step between writing and running the program.

For this reason, quantity calculus systems that rely on just-in-time compilation can be helpful. Here, the software performing quantity calculus is compiled to machine code the first time it is run. Hence, we get the compile-time benefit of unit checking with the convenience of interactivity. A prime example of this approach is the \texttt{Unitful} package\cite{Keller2023} for the Julia programming language\cite{Bezanson2017, Roesch2023}. It is one of the most popular Julia packages with $428$ direct reverse dependencies at the time of writing. \texttt{Unitful} utilizes Julia's features of multiple dispatch and type inference to provide quantity calculus where the overhead is independent of the size of the data and how many times the same code is run. We illustrate this by a function that accepts an array of length measurements, squares the individual lengths, adds a constant area to each of these squares and finally sums all the areas together:
\begin{verbatim}
	function sum_of_squares_plus_constant(measurements, increment)
        sum(x -> x * x + increment, measurements)
	end
\end{verbatim}

When the function is called with \verb|sum_of_squares_plus_constant([4.5, 5.5, 1.1]u"m", 3.2u"m^2")|, Julia first checks the types of the arguments to the function, which in this case are \\
\verb|Vector{Quantity{Float64, L, FreeUnits{(m,), L, nothing}}}| and\\
\verb|Quantity{Float64, L^2, Unitful.FreeUnits{(m^2,), L^2, nothing}}|. Before execution, a specific instance of the function \verb|sum_of_squares_plus_constant()| with this specific call signature must be available as machine code. In Julia terminology, such an instance of the function is referred to as a \emph{method}. If the requested method is available in the compiler cache, evaluation of the function can start right away by reusing the existing machine code. Otherwise, the Julia compiler is engaged to compile this method.

Upon compilation, type inference is used in every intermediate step. Since the units are encoded as part of the type of the input parameters, the type inference works on the units too. Hence, the compiler is able to infer that the result is an area with unit of measure $\SI{}{m^2}$. When the method is run, only numeric calculations take place. Unit consistency is ensured by interpreting the resulting scalar value to be of type \\
\verb|Quantity{Float64, L^2, Unitful.FreeUnits{(m^2,), L^2, nothing}}|.

If the function is called with \verb|sum_of_squares_plus_constant([4.5, 5.5, 1.1]u"m", 3.2u"ft^2")|, we get additions between quantities with units $\si{m^2}$ and $\si{ft^2}$. These units both represent area and are thus compatible quantities. \texttt{Unitful} is able to detect this and use its built-in conversion factor between $\si{m}$ and $\si{ft}$ to make the appropriate conversion. Hence, at runtime, Julia knows that the return value of the function will be \verb|Quantity{Float64, L^2, Unitful.FreeUnits{(m^2,), L^2, nothing}}| and the conversion problem from $\si{ft\squared}$ to $\si{m\squared}$ is resolved by a hidden multiplication produced by the compiler. The example points toward a benefit of unit-awareness beyond just checking for correctness: Computations on compatible quantities with different units of measure can be done without explicitly writing code for executing the conversions.

As a final example, when processing the function call \\
\verb|sum_of_squares_plus_constant([4.5, 5.5, 1.1]u"m", 3.2u"m")|, \texttt{Unitful} detects that we are trying to add a length to an area and will thus raise a \texttt{DimensionError} complaining that $\si{m^2}$ and $\si{m}$ are incompatible units.

Successful type inference is a requirement for \texttt{Unitful} to be performant. A simple example where the types cannot be inferred at compile time is:
\begin{verbatim}
function sign_dependent_unit(num)
    if num > 0.0
        return 1.0u"m"
    else
        return 1.0u"m^2"
    end
end
\end{verbatim}

Julia has no way of knowing which of the two branches to take as the sign of the number is not part of the function call signature. Hence, it is unable to infer the return type. Although the code is not type-stable it will still run, but much slower as quantity calculus has to be resolved at runtime. The major penalty in such cases is not necessarily the cost of the quantity calculus computations per se, but rather the fact that the type system has to do inference at runtime.

To deal with such cases, the Julia package \texttt{DynamicQuantities}\cite{Cranmer2026} has been developed. In this package, the unit is not part of the type signature for the values, but rather additional data which is tagged on to the numbers. The run-time quantity calculus is performed by \texttt{DynamicQuantities}'s own type inference algorithm and does not invoke Julia's type inference machinery. Thus \texttt{DynamicQuantities} is much faster than \texttt{Unitful} in cases where the concrete units cannot be inferred at compile-time. 

Recently, the Julia package \texttt{FlexUnits}\cite{Ruben2026} has been developed for bridging the gap between static compilation inference and runtime inference by providing the benefits of statically inferring types when it is possible, while still efficiently handling units where type inference is infeasible.

\subsection{Code reuse and ecosystem integration}

Another important limitation of quantity calculus systems is the software ecosystem supporting them. Usually, the quantity calculus systems only directly support basic arithmetic, comparison and conversion. Out of the box support for more advanced features such as automatic differentiation, regression, linear algebra, optimization, or differential equations is usually lacking because the libraries implementing such procedures are not written with quantity calculus in mind. Although it is theoretically possible to rewrite such libraries to be unit-aware, this would most likely need extensive effort.

Some of the most promising developments have occurred in the ecosystem surrounding the \texttt{Unitful} package, where there have been attempts to integrate units in more complex processes including automatic differentiation (\texttt{UnitfulChainRules}\cite{Buercklin2026} and \texttt{UnitfulDual}\cite{Sierra2023}), linear algebra (\texttt{UnitfulLinearAlgebra}\cite{Gebbie2026}), 
dimensional reduction (\texttt{UnitfulBuckinghamPi}\cite{Rosa2022}), and optimization (\texttt{UnitJuMP}\cite{Flatberg2023}). These packages are mostly in a prototype and development stage, and have yet to see widespread adoption.

The focus for our further discussion will be on unit-aware solvers for ordinary differential equations (ODEs) that already exist in stable and well-documented software packages.

A numeric ODE solver acts as a framework. The user provides a black-box callback function $f$ which describes the rate of change in the system, time span of simulation, parameters, and starting conditions to the solver. The objective of type-awareness in this context should be to guard against user errors, ease setup of the problem, and simplify interpretation of results. Hence, the solvers must be able to understand the units, pass quantities with their units to the user-provided function and finally return results with the correct units attached.

There are in general two approaches for handling units in an ODE solver. The first is to have the units checked when initiating the system with the units stripped away for the subsequent computations and only attached again for the final results. The second one is to check unit consistency in every operation throughout the process, meaning that the units will be propagated through the internal routines of the ODE solver.

For the former approach, the Julia package \texttt{ModelingToolkit}\cite{Ma2021} provides model simulation through composable graph transformation of the equations and supports model validation with unit checking. Here, the units are just used for model validation and are stripped away internally, meaning that units of measure are not propagated through the solver. The main limitation of this approach is that the model must to be represented by symbolic equations. Hence, for systems where the number of model parameters and variables is large or the function describing the process is complex, using \texttt{ModelingToolkit} might be cumbersome, slow, or outright infeasible due to the overhead and complexity of writing and processing the system symbolically.

For the latter approach, the main Julia package for solving ODEs, \texttt{DifferentialEquations}\cite{Rackauckas2017} provides support for solving systems with \texttt{Unitful} quantities. Due to Julia's multiple dispatch, \texttt{DifferentialEquations} can work with arbitrary numeric types as long as they obey some basic conventions. Arbitrary precision numbers and \texttt{Unitful} quantities can to a large degree piggy-back on the same type-generic code. This includes functions such as \texttt{zero(x)} which by convention returns an array with the same shape and element type as \texttt{x}, but where all the elements are initialized to zero.

Still, some operations do require customization to handle units. A prime example is vector norms, which commonly occur in ODE solvers with adaptive timesteps. The norm is supposed to be a dimensionless scalar. A straight-forward computation

\begin{equation}
	\left\|\mathbf{x}\right\| = \sqrt{\sum_{i=1}^{n}\left|x_i\right|^2}
\end{equation}
will still keep the units if $\mathbf{x}$ is a vector with \texttt{Unitful} quantities. Hence, for this particular purpose, \\ \texttt{DifferentialEquations} must explicitly define an overload of the norm function for \texttt{Unitful} quantities to work as intended.

Currently, \texttt{Unitful} integration is supported for most explicit ODE solvers of \texttt{DifferentialEquations} such as Runge-Kutta methods. However, stiff ODE problems pose a challenge as implicit solvers such as Rosenbrock methods require linear algebra operations where \texttt{Unitful} quantities are not supported yet. From a user standpoint, this limitation seems artificial. Whether the user has handled the units of measure correctly should be independent of the solver. The incompatibility with implicit solvers is a technical limitation due to the fact that \texttt{Unitful} quantities are propagated into the internal workings of the ODE solver.

Outside the Julia ecosystem, the recently developed software package \texttt{SAIUnit}\cite{Wang2025} integrates units of measure into the Python array framework JAX. Through integration with the JAX-based differential equation solver package \texttt{Diffrax}\cite{Kidger2021}, the authors demonstrated unit-aware solution of differential equations with no measurable overhead. However, getting \texttt{Diffrax} to work with \texttt{SAIUnit} required making a custom fork of \texttt{Diffrax} that was deemed unsuitable for the main development branch\cite{He2025}.

\subsection{Array model limitations}

\label{sec:limitations}
Many computing environments such as NumPy, R and MATLAB are centered around arrays with a relatively small number of available element types such as 32-bit integers or 64-bit floating point numbers. By default, these arrays are \emph{homogeneous} in the sense that every element of the same array is of the same type and there is nothing distinguishing an element from another except for the numerical value. In addition, these arrays are by default \emph{flat} meaning that it holds values directly without having any further inner structures. In a flat array, the only way to refer to a specific element is through a numeric index. Similarly, the only way to refer to a group of elements inside the array is numeric slice where the indices of each of the elements in the group is specified.

When using units of measure, we want the unit to be reflected in the element so we can distinguish between values like \SI{1.0}{\meter} and \SI{1.0}{\kilogram}. Some quantity calculus libraries such as \texttt{Pint} in Python and \texttt{units} in R enable handling units in an array by storing the numbers themselves inside a flat homogeneous array, but still keep a wrapper where the type information is stored. For \texttt{Unitful} in Julia this integration is even smoother as arrays in Julia by default are parametric types \verb*|Array{T}| where the element type \verb*|T| in theory can be any type. The Julia compiler is then able to infer quantity calculus of array operations at compile-time and run-time performance will therefore be similar to computing on the underlying numbers.

However, for some applications the default array model in Julia is a limitation. This becomes apparent when solving more complex problems such as the orbital mechanics ODE discussed by \cite{Rackauckas2025}:

\begin{align*}
	\dfrac{\mathrm{d}\mathbf{r}}{\mathrm{d}t} &= \mathbf{v}  \\
	\dfrac{\mathrm{d}\mathbf{v}}{\mathrm{d}t} &= - \frac{\mu\cdot \mathbf{r}}{\left\|\mathbf{r}\right\|_2^3} \\
\end{align*}

Here, $\mathbf{r}$ and $\mathbf{v}$ are vectors with the same length corresponding to the number of space dimensions. The units involved in the system are:

\begin{itemize}
	\item The elements of $\mathbf{r}$ have unit \si{\kilo\meter}
	\item The elements of $\mathbf{v}$ have unit \si{\kilo\meter\per\second}
	\item The parameter $\mu$ has unit \si{\kilo\meter\cubed\per\second\squared}
\end{itemize}

From the user's perspective, using a flat homogeneous array to represent the system consisting of $\mathbf{r}$ and $\mathbf{v}$ is cumbersome. First, instead of remembering that indices $1$ to $3$ of the array \verb|u| refer to $\mathbf{r}$ and indices $4$ to $6$ refer to $\mathbf{v}$, we want to refer to these components by name by typing \verb|u.r| and \verb|u.v|. Second, using the default \verb|Array| type would make the structure type-unstable since the element type \verb|T| in that case cannot be a concrete type. Hence, the compiler must type-check any access to the array on runtime, causing considerable slowdowns. In Julia, solving the two aforementioned problems is relatively easy by creating a custom structure:

\begin{verbatim}
struct orbital_mechanics_variables{DistanceType, SpeedType}
    r::Vector{DistanceType}
    v::Vector{SpeedType}
end
\end{verbatim}

This construction is type-stable which makes it performant. For all code written specifically for this system, this approach would most likely suffice. However, pre-written library routines such as linear algebra, automatic differentiation, optimization, and ODE solvers would not understand how to operate on such a structure. In Julia, \texttt{DifferentialEquations} expects all system variables to be contained in a single array. Theoretically it would be possible to contain both $\mathbf{r}$ and $\mathbf{v}$ with the default array model by concatenating the two of them, but this brings up some challenges:

\begin{enumerate}
	\item Heterogeneity of the element types confuses the internal routines of \texttt{DifferentialEquations} such that an error is returned.\label{point:error}
	\item Since \texttt{Unitful} uses two different types to represent the elements of $\mathbf{r}$ and $\mathbf{v}$, the resulting array won't have a single concrete element type. Julia does support combing element types in a single array, but in that case the element type is not concrete and all unit-checking must occur at runtime.\label{point:performance}
	\item From a user perspective, it is useful to extract the components $\mathbf{r}$ and $\mathbf{v}$ from the overall array by name such as \verb|u.r| and \verb|u.v| instead of having to keep track of the numeric indices each of the components are stored at.\label{point:structure}
\end{enumerate}

For resolving these problems, we can utilize that \texttt{DifferentialEquations} (and similar Julia packages) work on the abstract type \texttt{AbstractArray}. This may be an ordinary \texttt{Array}, but also opens for other kinds of structures that are functionally similar to arrays, but can have other features and be implemented in completely different ways\cite{Rackauckas2017}. For a custom array structure to work with \texttt{DifferentialEquations}, it has to implement a certain interface. This interface is informal in the sense that there is no formal definition of which functions need to be in place, nor how they should behave, nor any enforcement by Julia that a type satisfies a given interface.

A key property to satisfy in the expected array interface is broadcasting. This is a Julia language construct for applying scalar functions element-wise to an array. Let us assume we have two Julia arrays \verb|A_1| and \verb|A_2| in addition to two scalars \verb|k_1| and \verb|k_2|. The expression \verb|k_1 .* A_1 .+ k_2 .* A_2| then defines the operation of multiplying the scalars into their respective arrays and adding the results into a single array. Unlike similar operations in most other programming languages, this computation does not make temporary arrays holding the results of \verb|k_1 .* A_1| and \verb|k_2 .* A_2|. Instead, Julia computes the expression using what is referred to as \emph{syntactic loop fusion} where all the operations are collapsed into a single loop producing the results of the output one by one. Conceptually, this broadcast can be thought of rewriting the statement to a loop where \verb|k_1 * A_1[i] + k_2 * A_2[i]| is evaluated for all suitable values of $i$\cite{Johnson2017}. Broadcasting in Julia is not merely syntactic sugar to avoid writing out loops, but also extend the generality of the code beyond what a loop rewrite can achieve. Julia supports both allocating broadcasts such as \verb|k_1 .* A_1 .+ k_2 .* A_2| where the result is materialized in a newly formed array and in-place broadcasts such as \verb|A .= k_1 .* A_1 .+ k_2 .* A_2| where the elements of the result are assigned into their respective slot in an array on the left side of the expression.

Our first example of an array structure made to circumvent the restrictions of the default \texttt{Array} type is \texttt{ComponentVector} from the Julia package \texttt{ComponentArrays}\cite{Diegelman2026}. It allows the programmer to put both $\mathbf{r}$ and $\mathbf{v}$ into an array \texttt{u} where the individual member arrays \texttt{r} and \texttt{v} can be accessed by names by typing \texttt{u.r} and \texttt{u.v}. At the same time, operations over the entire structure work as one would expect for an array. Hence, \texttt{ComponentVector} can be thought of as hybrid of a struct and an array. To the user it acts like as a struct with named fields, but to the ODE solver, it acts as a plain numeric array. By wrapping the system variables into a \texttt{ComponentVector} before feeding it to the ODE solver, the listed challenge \ref{point:structure} is resolved. Challenge \ref{point:error} is partially resolved by \texttt{ComponentVector}. For the benchmark presented in Section \ref{sec:benchmarking}, we successfully used \texttt{ComponentVector} to solve the ODE system with the non-allocating interface, but an internal error was raised when we tried solving the same problem with the allocating interface.

Despite these improvements, challenge \ref{point:performance} regarding performance remains. This is because \texttt{ComponentVector}'s default underlying storage is a plain numeric array, which is only optimized for holding a single concrete element type. Using different \texttt{Unitful} quantities inside the same structure does still work. However, since the elements in this case are not of the same type, it forces the compiler to defer type inference and thus unit checking to runtime, considerably slowing down the computations. In theory, much of this overhead could be resolved by using \texttt{DynamicQuantities} instead of \texttt{Unitful} in this setting, but this approach does not currently work with \texttt{DifferentialEquations}\cite{Cranmer2023}.

Resolving this performance issue requires a more sophisticated data structure where additional type information is provided such that the compiler is able to know the concrete type of all the components of the structure. The data type \texttt{ArrayPartition} from the package \texttt{RecursiveArrayTools}\cite{Rackauckas2026} aims to allow for efficient handling of such cases where the units are non-homogeneous. An \texttt{ArrayPartition}, \texttt{A}, is a collection of individual arrays \texttt{A.x[1]}, \texttt{A.x[2]}, \textellipsis, \texttt{A.x[n]} where \texttt{A} supports the interface expected by \texttt{DifferentialEquations}. \texttt{A} contains a type parameter \texttt{S}, which is a tuple that dictates the concrete type of each of the sub-arrays. Hence, the Julia compiler will have sufficient information for making type inference when using an \texttt{ArrayPartition} inside an ODE solver.

For such a structure, direct numeric indexing such as \texttt{A[i]}, where $i$ is an integer, cannot be made type-stable because the Julia compiler does not know in advance which component of \texttt{A} the element \texttt{A[i]} comes from and is hence unable to infer its type. This means that broadcasting cannot be evaluated in a type-stable manner by the default method of computing \verb|k_1 .* A_1[i] .+ k_2 .* A_2[i]| for all suitable values of $i$. Instead, \texttt{ArrayPartition} overloads the methods for broadcasting such that the overall broadcast \verb|k_1 .* A_1 .+ k_2 .* A_2| is split into a series of broadcasts over its components,\\ 
\verb|k_1 .* A_1.x[1] .+ k_2 .* A_2.x[1]|, \verb|k_1 .* A_1.x[2] .+ k_2 .* A_2.x[2]|, \textellipsis, \\
\verb|k_1 .* A_1.x[n] .+ k_2 .* A_2.x[n]|. Each of the broadcasts over the sub-arrays is homogeneous and type-stable. For this reason, a type-stable broadcast over the entire \texttt{ArrayPartition} is achieved by combining the broadcasts for each of its member arrays, thus making broadcasting computationally efficient. Since \mbox{\texttt{DifferentialEquations}} does not explicitly use numeric indexing of arrays, but rely on broadcasting and type-generic interface functions, this allows \texttt{ArrayPartition} to solve heterogeneous ODEs in a unit-aware fashion without incurring runtime overhead.

In spite of its advantage over \texttt{ComponentVector} in terms of performance, \texttt{ArrayPartition} has some downsides of its own. It does not directly allow for mutable scalar components, meaning that an operation such as \verb|A.x[1] = 4.5| is disallowed. This makes it more difficult to deal with problems such as the Lonenz system\cite{LORENZ1963}
\begin{align*}
	\dfrac{\mathrm{d}x}{\mathrm{d}t} &= \sigma\left(y-x\right)\\
	\dfrac{\mathrm{d}y}{\mathrm{d}t} &= x\left(\rho-z\right)-y\\
	\dfrac{\mathrm{d}z}{\mathrm{d}t} &= xy-\beta z,\\
\end{align*}

\noindent because \texttt{ArrayPartition} mandates that the scalars $x$, $y$, and $z$ must be wrapped in length-one arrays when used with \texttt{DifferentialEquations}. Furthermore, \texttt{ArrayPartition} does not allow named components. The individual components must be accessed by a numerical index, such as \texttt{A.x[1]} and \texttt{A.x[2]} instead of \texttt{A.r} and \texttt{A.v}. \texttt{RecursiveArrayTools} does provide a type \texttt{NamedArrayPartition} which allows the components be accessed by names as in \texttt{ComponentVector}, but \texttt{NamedArrayPartition} suffers from the limitation that all of the sub-arrays must be of the same type. Finally, as discussed in section \ref{sec:benchmarking}, \texttt{ArrayPartition} still suffers from performance problems in certain cases.

\texttt{FlexUnits} has taken a separate approach for solving ODEs with unit-checking. Passing the units through the internals of the differential equation solver may result in reduced performance and bugs that are hard to troubleshoot. Instead the documentation of \texttt{FlexUnits} prescribes another approach\cite{Gonzalez2026} where the units are not necessarily propagated through the entire chain of internal computations inside the ODE solver, but rather re-attached once the array of system variables enters the ODE function. In this approach, the user creates  custom array structures for the system variables and parameters. These structures subtype \texttt{FlexUnit}'s \texttt{QuantFieldVector} which provides the property that numeric indexing into the structure strips away the unit.

The approach taken by \texttt{FlexUnits} has the chief advantage that unit checking relies less on the ODE solver and thus escapes the problems with performance and compatibility with units. This means that the approach can work with more ODE solvers without any modifications, including the implicit algorithm \texttt{Rodas5P}. On the flip side, boilerplate code has to be written by the user. First, the user must apply the struct definition syntax of Julia to create the structures for holding the system parameters and variables. Second, the user-written ODE function has to be modified to attach the units of measure from a unitless vector upon function entry, and a manual function call is inserted to validate the units and stripping the units away upon function exit. From our point of view, this resembles a procedure where units are explicitly stripped before being passed to third-party code and re-attached later in user code, a procedure which is tedious to write and prone to user error.

Yet another approach is taken by the differential equation solver package \texttt{Boost.Odeint}\cite{Ahnert2011} in C++. It allows for checking units by allowing elements types to be \texttt{Boost.Units} quantities. Heterogeneous systems of quantities like in the orbital mechanics example are also supported by wrapping them inside a \texttt{Boost.Fusion} container\cite{Ahnert2026}. However in our experience, the code for setting up such a simulation may quickly become cumbersome especially when an observer for outputting intermediate results is required. In addition, the documentation for \texttt{Boost.Odeint} warns that using \texttt{Boost.Units} may make the compiler take a very long time to process the program and use gigabytes of memory during compilation even for relatively simple systems. We ran a search across GitHub (on the 19\textsuperscript{th} of October 2026) searching for code containing all of the three queries \texttt{boost::numeric::odeint}, \texttt{boost::fusion}, and \texttt{boost::units}. Most of the hits was code from the \texttt{Boost.Odeint} examples or its associated units tests with only a couple of independent use cases where this usage pattern appeared outside the development of Boost itself. Hence, we conclude that even though \texttt{Boost.Odeint} can do unit checking for heterogeneous ODE systems, this feature is so obscure and complicated that it is of little practical utility to developers.

To summarize, none of the existing array types do to our knowledge resolve all of challenges \ref{point:error}, \ref{point:performance}, and \ref{point:structure} while still not requiring writing extensive problem-specific boilerplate code.

\section{Our contribution: \texttt{HeterogeneousArrays}}

We created our own Julia package named \texttt{HeterogeneousArrays} which is available at GitHub (\url{https://github.com/yaccos/HeterogeneousArrays}) and on the Julia package index. It implements an array structure named \texttt{HeterogeneousVector} which supports both mutable scalar and array fields for storing heterogeneous element types. Like \texttt{ComponentVector}, its components can be addressed by name. However, unlike \texttt{ComponentVector}, a \texttt{HeterogeneousVector} stores the respective element types of the components as part of its type signature and ensures that broadcasts over the entire array and component access is type-stable even if the components contain different element types.

\subsection{Design choices}

We wanted to create a structure which resolves all of challenges \ref{point:error}, \ref{point:performance}, and \ref{point:structure} we pointed out in section \ref{sec:limitations} for the default array model. This would allow us to solve differential equations with unit checking when applying distinct \texttt{Unitful} quantities for the components of the system variables without any overhead related to unit checking. This leads to the following design choices:

\begin{itemize}
	\item Components may be both scalars or arrays. These components should be accessed by name in a type-stable manner. From the user's perspective they should behave the same way as array or scalar fields in a struct.
	\item The element types of each component should be concrete\footnote{Nested \texttt{HeterogeneousVector}s are possible, but do not constitute the intended use case}, but they can be different across the components.
	\item Each \texttt{HeterogeneousVector} has a static type parameter \texttt{S} which dictates its structure: Which components exist, their names, their ordering, their element types, and whether they are array or scalar components. The length of the array components is not stored as part of the type parameters as this is not essential to make the desired operations type-stable.
	\item The entire structure is treated as an array where the elements are ordered. Numeric indexing into this overall ordering such as \verb|u[i]| is supported. However,  this operation can in general not be made type-stable because there is not way for the compiler to tell which component \verb|u[i]| originates from and hence its type. For this reason, such indexing is intended as a fallback for procedures that are not performance critical such as printing.
	\item Broadcasting over the entire structure must be supported and be type-stable for various classes of broadcasts: This includes:
	\begin{itemize}
		\item Binary operations between two \texttt{HeterogeneousVector}s such as \verb|u_1 .+ u_2|.
		\item Binary operations between a scalar and a \texttt{HeterogeneousVector} such as \verb|k .* u|.
		\item Unary function application over a \texttt{HeterogeneousVector} such as \verb|sqrt.(u)|.
		\item Assigning a unary function broadcast over a \texttt{HeterogeneousVector} into a flat array. This is required for ODE solvers to compute residuals, which may require operations such as\\
		\verb|residuals .= ustrip.(norm.(u))|. This case is special because even though \verb|u| contains heterogeneous units, they are stripped away by the computations and the results end up in the same flat homogeneous array.
		\item Combinations of the aforementioned classes of broadcasts.
	\end{itemize}
	\item All of the operations \texttt{DifferentialEquations} expects of arrays such as \texttt{similar()} and \texttt{zero()} should be supported in a type-stable manner.
	\item The structure should propagate without type instability through the ODE solver. It should reach the user-defined ODE function and other callbacks at all invocations. In addition, the structure should be used in intermediate and finals results.
	\item No modifications aside from the problem formulation and the model's parameters should be necessary to switch between calculating with units or with plain numbers. In particular, the user-defined ODE function should not need to change based on whether the \texttt{HeterogeneousVector} contains \texttt{Unitful} quantities or plain numbers.
	\item For a user-defined ODE-function, the interface for interacting with a \texttt{HeterogeneousVector} should be identical to using a \texttt{ComponentVector}. This means \texttt{HeterogeneousVector} and \texttt{ComponentVector} can be used interchangeably inside the ODE solver without any need for rewrites.
\end{itemize}

\subsection{Trade-offs}

As part of the design process, we accepted some limitations of the structure:

\begin{itemize}
	\item Each of the components is stored as an independent value. This means that values for separate components are in general not stored in contiguous memory locations. In some cases, this may lead to slowdowns due to memory locality. In addition, this may also mean memory consumption is higher as the individual array members must store metadata such as the number of elements.
	\item Even though our structure aims to eliminate runtime overhead, compile-time handling of our structure may be costly and thus considerably lengthen the time to first solution compared to the conventional approach.
	\item Once a \texttt{HeterogeneousVector} is created, new components cannot be added, renamed or removed, the element type of existing components cannot be changed, nor can the lengths of the array members be modified. Only the numerical values of the elements may be altered.
	\item Some non-intended constructs such as nesting \texttt{HeterogeneousVector}s may overwhelm the compiler to the point that it is unable to make operations type-stable.
	\item Although Julia's array interface requires stating a type parameter \verb|T| for the element type, we cannot adhere to this convention because we have multiple concrete element types inside the same structure.
	\item A \texttt{HeterogeneousVector} containing \texttt{Unitful} quantities will not work with a method that does not support \texttt{Unitful} quantities to begin with. In particular, this includes to our knowledge all implicit solvers of \texttt{DifferentialEquations}.
	\item Some code and functions expect the element type of an array to be homogeneous and concrete. Hence, the fact that \texttt{HeterogeneousVector} contains heterogeneous element types may cause crashes which are hard to debug.
\end{itemize}

\subsection{Implementation}

In the underlying implementation of \texttt{HeterogeneousVector}, the components are stored inside Julia's built-in structure \texttt{NamedTuple}. This structure already supports storing and retrieving named fields in a type-stable manner, meaning that \texttt{HeterogeneousVector} can piggy-back on this functionality by passing property access such as \verb|u.x| down to the underlying \texttt{NamedTuple}.

On the flip side, tuples in Julia are not mutable, whereas we want the user to be able to set the contents of components at any time. Hence, by default an assignment like \verb|u.num = 10| would not be possible as the underlying tuple cannot be modified. The way \texttt{HeterogeneousVector} circumvents this limitation is to ensure all components are wrapped in mutable containers. For array components, this is achieved by letting the field be a base \texttt{Array}. Here, the underlying array storage does not change, but its elements can. For scalar components, the task is a bit trickier as scalars are not by default mutable. \texttt{HeterogeneousVector}'s method of circumventing this problem is to not store the scalar directly in the \texttt{NamedTuple}, but rather a mutable \texttt{RefValue} that points to the scalar. The methods for setting and getting scalar values from a \texttt{HeterogeneousVector} invisibly wrap and unwrap this reference. Hence, to the user \texttt{HeterogeneousVectors} behaves as if scalars are stored directly inside the structure.

\texttt{HeterogeneousVector} is a parametric type with two type parameters. The first type parameter \verb|T| is the element type parameter present in the parent abstract type \texttt{AbstractArray}. For most type-stable array structures, this is a concrete type, but since \texttt{HeterogeneousVector} allows for type-stable operations even if element types are heterogeneous, this type parameter does not really serve its canonical purpose. However, some of the internal routines of \texttt{DifferentialEquations} are custom-made to handle situations with heterogeneous units and consider a non-concrete element type a trigger for unit-aware behavior. For this reason, \texttt{HeterogeneousVector} follows a convention where the type parameter \verb|T| is taken to be the promoted element type of the element types of each of its components. For a typical use case with \texttt{Unitful} quantities, this promoted type is \verb|Quantity{Float64}|, which is not a concrete type, but still supports certain functions such as \verb|Unitful.numtype()|. For ensuring type-stable computations, the second type parameter \verb|S| is more important. It is identical to the type signature of the underlying \texttt{NamedTuple} and thus yields sufficient information to the Julia compiler to keep it informed of the names of the components in addition to their respective element types.

The main challenge of the implementation is to make broadcasting type-stable and efficient. Julia's default implementation of broadcasting uses an explicit loop over each element, but this approach would not ensure type-stability for \texttt{HeterogeneousVector}. Instead, broadcasting for \texttt{HeterogeneousVector} is implemented by a procedure that reduces a broadcast over the entire structure to a series of broadcasts for the individual components at compile-time. Since the element types of the individual components are homogeneous, each of the broadcasts over the components can be made type-stable, in turn making the overall broadcast type-stable.

\begin{figure}
	\centering
	\includegraphics[width=.9\textwidth]{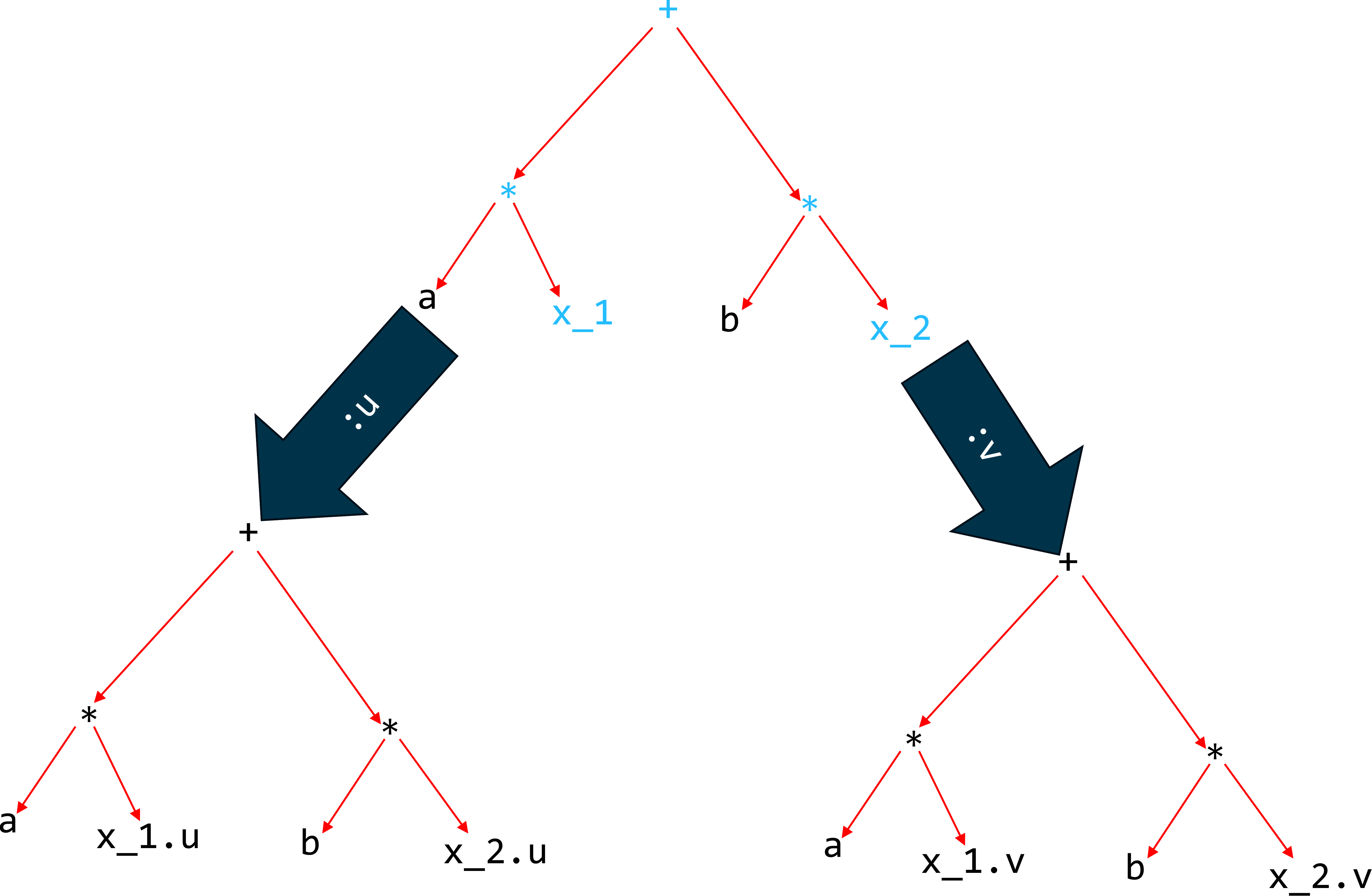}
	\caption{Illustration of how \texttt{HeterogeneousVector} unpacks the heterogeneous broadcast \texttt{y .= a .* x\_1 + b .* x\_2} into two homogeneous broadcasts \texttt{y.u .= a .* x\_1.u .+ b .* x\_2.u} and \texttt{y.v .= a .* x\_1.v .+ b .* x\_2.v}. The \textcolor{lightblue}{light blue text color} indicates either a \texttt{HeterogeneousVector} or a broadcast over a \texttt{HeterogeneousVector}, whereas black text color indicates either a homogeneous type or a broadcast over homogeneous types.}\label{fig:broadcast_tree}
\end{figure}

Let us consider an example: We want to compute the element-wise operation \verb|y .= a .* x_1 .+ b .* x_2|. Here, \texttt{y}, \texttt{x\_1}, \texttt{x\_2} are \texttt{HeterogeneousVector}s, each with fields \texttt{u} and \texttt{v} while \texttt{a} and \texttt{b} are scalars. During compilation this broadcast is decomposed into the two homogeneous broadcasts (which don't contain \texttt{HeterogeneousVector}s) \verb|y.u .= a .* x_1.u .+ b .* x_2.u| and \verb|y.v .= a .* x_1.v .+ b .* x_2.v|. Both of these broadcasts are homogeneous and thus easy to make type-stable. For making the overall broadcast type-stable, Julia must know the decomposition at compile-time and must hence utilize that the structure of the broadcast is recorded in the type parameters of the broadcast object. This is achieved by metaprogramming where we define a generated function which traverses the syntax tree of the broadcast (Figure \ref{fig:broadcast_tree}) and returns the expression for the decomposed broadcast for each of the components.

For the special case of in-place broadcasts where the destination is a flat array such as \\
\verb|residuals .= ustrip.(norm.(u))|, another trick must be employed. The right hand side of the expression can be decomposed into its components as usual, but the destination on the left hand side is not a \texttt{HeterogeneousVector} and thus lack components. The solution to this problem is to compute the integer range indices of each component and materialize the broadcast results for a given component into a view of the left hand side array corresponding to the integer range of the component.

\section{Benchmarking}

\label{sec:benchmarking}
We benchmarked the orbital mechanics presented in Section \ref{sec:limitations} with and without units by running the benchmark script of
\texttt{HeterogeneousArrays}\cite{Pettersen2026}. We used the \texttt{Tsit5} solver where the solver was run $100$ times on the same problem for each case to measure the dispersion of the results. For completeness, we used two different interfaces to \texttt{DifferentialEquations}, the allocating interface (the user-provided ODE function allocates and returns an array with the derivatives) and the non-allocating interface (the ODE function populates a preallocated array with the derivatives in-place).

The ecosystem consisted of Julia v1.12.6, \texttt{BenchmarkTools} v1.8.0, \texttt{FlexUnits} v0.6.6, \texttt{DifferentialEquations} v8.0.3, \texttt{HeterogeneousArrays} v0.2.0, \texttt{Unitful} v1.29.0, \texttt{RecursiveArrayTools} v3.54.0, and \texttt{ComponentArrays} v0.15.44. The benchmark was run on a ThinkPad X1 Carbon Gen 12 laptop. Its processor was an Intel(R) Core(TM) Ultra 7 165U and had 64 GB of RAM where the CPU ran at a base frequency of 1.7 GHz with a maximum boost frequency of 4.9 GHz.

The combination of \texttt{ComponentVector} and \texttt{Unitful} could not be benchmarked with the allocating interface due to incompatibilities in the libraries. As we mentioned earlier, the combination of base \texttt{Vector} and \texttt{Unitful} does not work in \texttt{DifferentialEquations}. We attempted adapting the examples in the \texttt{FlexUnits} repository to include this quantity calculus system in our benchmark. However, due to the immaturity of the integration between \texttt{FlexUnits} and \texttt{DifferentialEquations} there was no easy way to include \texttt{FlexUnits} into the benchmark while still treating \textbf{r} and \textbf{v} as separate logical components. This is because the prescribed array type \texttt{QuantFieldVector} in the \texttt{FlexUnits} example only works as intended when the individual member components are scalars.

The benchmark for the plain \texttt{Vector} structure was conducted by concatenating the values for \textbf{r} and \textbf{v} into a raw numeric array. In the ODE function, the components were logically separated by creating a view into the \texttt{Vector} using hard-coded values for the indices taken up by \textbf{r} and \textbf{v}.

The results are shown in Table \ref{tab:orbital_mechanics_benchmark}. Using the plain \texttt{Vector} type required considerably less time and memory compared to the other data structures. We observe the severe performance penalty of using units of measure with \texttt{ComponentVector}, which can be explained by the type-instability with the heterogeneous units of measure. Also, using the allocating interface resulted in considerable slowdowns for \texttt{ComponentVector} even though units were not used in this case.

The improvements of \texttt{ArrayPartition} practically eliminate the overhead of unit checking, but only for the allocating ODE interface. For the non-allocating interface, there is still considerable overhead of unit-checking on par with that of \texttt{ComponentVector}.

Profiling this slow case, we found it to be due to the way \texttt{ArrayPartition} handles broadcasting. When turning a heterogeneous broadcast into a homogeneous broadcast, the broadcasting machinery must inspect the structure of the broadcast and transform it into a series of homogeneous broadcasts. For the broadcast to be efficient, this expansion must be done at compile-time. However, in this example the compiler gives up on inferring the broadcast at compile-time because of deep nested recursion and hence leaves it to the runtime. This type-instability is the reason why \texttt{ArrayPartition} fails to deliver the desired performance.

With the exception of \texttt{Vector}, \texttt{HeterogeneousVector} was about as fast as or faster than the other array interfaces with no detectable overhead due to unit checking. The runtime overhead of quantity calculus compared to raw numbers is eliminated, but using such a structure is still slower than a plain \texttt{Vector}. Reducing this performance gap between \texttt{HeterogeneousVector} and \texttt{Vector} is a topic for future work.

\begin{table}
	\centering
	\caption{Results from benchmarking the Orbital Mechanics ODE example with minimum execution time, standard error of the mean execution time, the number of allocations and the amount of memory allocated per simulation.}
	\label{tab:orbital_mechanics_benchmark}
	\begin{tabular}{lllrrrl}
		\toprule
		Array structure & Unit handling & ODE interface & Min (ms) & StdErr (ms) & Allocs & Memory \\
		\midrule
		Vector              & None    & Allocating      &  1.1285 & 0.3599 & 122470 &  6684.6 KiB \\
		Vector              & None    & Non-allocating  &  0.4184 & 0.0067 &  11922 &   717.7 KiB \\
		ComponentVector     & None    & Allocating      & 34.3436 & 1.3602 & 313448 & 12836.2 KiB \\
		ComponentVector     & None    & Non-allocating  &  2.5280 & 0.0620 &  40739 &  1853.9 KiB \\
		ComponentVector     & Unitful & Non-allocating  & 31.3211 & 0.5698 & 447033 &  8521.4 KiB \\
		ArrayPartition      & None    & Allocating      &  2.1813 & 0.6728 & 200734 &  7906.8 KiB \\
		ArrayPartition      & None    & Non-allocating  &  0.9024 & 0.2294 &  27220 &  1109.7 KiB \\
		ArrayPartition      & Unitful & Allocating      &  2.4670 & 1.2469 & 232888 &  9261.4 KiB \\
		ArrayPartition      & Unitful & Non-allocating  & 33.4324 & 1.1505 & 268399 & 13754.3 KiB \\
		HeterogeneousVector & None    & Allocating      &  2.5896 & 1.1516 & 197354 &  7838.1 KiB \\
		HeterogeneousVector & None    & Non-allocating  &  1.0236 & 0.2678 &  28425 &  1198.7 KiB \\
		HeterogeneousVector & Unitful & Allocating      &  2.4291 & 0.9899 & 233674 &  9267.4 KiB \\
		HeterogeneousVector & Unitful & Non-allocating  &  0.8453 & 0.2717 &  23173 &  1034.6 KiB \\
		\bottomrule
	\end{tabular}	
\end{table}

\section{Future directions}

While \texttt{HeterogeneousVector} is a working solution for representing heterogeneous units of measure, it does so by allocating each of the components as separate scalars or arrays. For some applications, such as when the underlying numeric types are different, this is a sensible approach. However, in case of \texttt{Unitful} quantities, the underlying floating point numeric type is the same and the unit of measure is not actually stored anywhere at runtime. For this reason, we suggest a novel array type which we call \texttt{CollectionVector}. This type should store heterogeneous units using a single homogeneous array, but have internal logic that ensures operations on the structure (except numeric indexing) are both unit-aware and type-stable. A major benefit of such a structure is that passing the array into a function that is not written to be unit-aware is as simple as reinterpreting the structure as a plain numeric array.

For supporting implicit ODE solvers, we see two different avenues of approach: Rewriting the implicit solvers to support units or constructing a unit-aware wrapper around the solvers.

For the first approach, units of measure must be propagated correctly through the internal operations inside the ODE solver, as is the case of the explicit solvers of \texttt{DifferentialEquations} with \texttt{Unitful} quantities. However, extending this approach to implicit solvers will require extensive work into gracefully handling units through linear algebra routines and since solvers use different algorithms internally, some families of solvers may require bespoke modifications to their internal workings. Although this approach could be expanded to make a user-friendly interface for a wide range of ODE solvers, we still fear that the development and maintenance burden of such a project may become disproportionately high.

Instead, we suggest a second approach by creating a wrapper around the ODE solver for handling units. This should ensure that units are correctly handled and checked when interfacing with user-written code, but inside the ODE solver, only plain numerics are used. Such an approach carries the advantage that the wrapper does not have to consider the solver's internal routines and hence supports a large range of solvers with a common codebase. To this end, our suggested \texttt{CollectionVector} will ensure easy conversion between unit-aware wrapper code and plain numeric arrays for the solver. Conceptually, such a solution is similar to the path taken by \texttt{ModelingToolkit}, but without the restriction of having to define the system in terms of symbolic equations.

In scientific computing, it is a common practice to normalize the equations into dimensionless quantities before solving the system for performance and numeric stability reasons\cite{Conesa2023}. Usually, this is done by hand and is prone to human error. We therefore suggest extending the idea of the Julia package \texttt{UnitfulBuckinghamPi}\cite{Rosa2022} into unit-aware normalization of ODE variables utilizing the Buckingham $\pi$ theorem\cite{Buckingham1914} to construct a normalized representation internally, which is faster to solve.

\section{Conclusion}

Adoption of units of measure in scientific computing is still an immature field with vast potential for improvement. Driven by the unique combination of features of the Julia programming language such as overloadable broadcasting, multiple dispatch, just-in-time compilation and parameterized data types, a viable ecosystem for unit-aware computing has begun to take shape. With our contribution in form of the package \texttt{HeterogeneousArrays}, we have simplified the modeling and programming of ODE systems containing heterogeneous units of measure without introducing any runtime overhead of quantity calculus. Only explicit solvers are currently supported by this approach, but we believe that concentrated efforts can bring the same benefits of unit-checking to all kinds of differential equation solvers.

\clearpage

\section*{Competing interests}\label{}
The authors declare no competing interests

\section*{Acknowledgments}
Thanks to Julia Mikhailova for contributing to the documentation for the \texttt{HeterogeneousArrays} package. This research was funded by Centre for New Antibacterial Strategies at UiT The Arctic University of Norway and grant HNF1688-23 from Helse Nord.

\printcredits

\bibliographystyle{cas-model2-names}

\bibliography{unit-refs}

\end{document}